# Quantum Information Network in VLEO for Secure Global Access to Quantum Computing Centers

***Authors:***
Jakob Buchheim*, Sabine Wölk*, Matthias Zimmermann, Lukas Pausch, Alexander Sauer, Björn Kubala, Benjamin Desef, Caroline Lösch, Andreas Bodschwinna, David Becker-Koch, Peter Kling, Kai Bongs

***Author information:***
German Aerospace Center (DLR), Institute of Quantum Technologies, Ulm, Germany
*These authors contributed equally to this work.

***Corresponding authors:***
Kai Bongs
Jakob Buchheim
Sabine Wölk

## 1 Abstract

We propose an application-driven concept for a satellite-based quantum information network (QIN) designed to give global secure access to large-scale quantum computing (QC) resources. Assuming that these will be housed in centralized quantum computing hubs, our goal is to allow secure usage of these devices, i.e., protecting not only data but also algorithms from access by third parties, a technique known as blind quantum computing (BQC). We suggest a quantum network architecture providing a direct quantum channel between quantum computing hub and user to enable BQC applications.

Our concept is based on the idea that economic quantum connections need to rely on small telescopes, such that a wide range of companies and other users can afford the investment. In our architecture, a constellation of 10,000 satellites in very low Earth orbit (VLEO) in principle permits access to the QIN from anywhere and at any time, depending on environmental conditions. Our scheme achieves a single connection path rate up to 10 kebit/s for a distance up to 9000 km, several orders of magnitude larger than previous quantum space network proposals. We demonstrate that 300 km-spaced VLEO-based repeater nodes offer superior connectivity over direct links with modest component requirements. Our network concept offers the ability to make hundreds of connections at the same time and enables access for BQC tasks requiring up to 10 Mebit per run (execution of a single quantum circuit and consecutive measurement) from all over the world. It further offers the perspective of increasing capacity by scaling the achievable connection rates via time and frequency multiplexing, as technology progresses.

## 2 Introduction

Quantum computing (QC) is assumed to have a multi-billion market potential [1]: With increasing capabilities of quantum computers, various industrial applications will become achievable in the fields of drug discovery, material simulations, chemical industry, or optimization problems in transport and logistics. We expect that practical real-world usage of high-performance QC will be via access to dedicated QC infrastructures similar to today’s high-performance computing (HPC) clusters. In fact, it is already the current mode of operation for providers like IBM, Google, AWS, IQM, etc., offering the ability to buy computation time on QC hardware to execute early implementations of quantum algorithms on real [2,3]. So far, all quantum algorithms (including their input and output data) that are running on these machines are known to the operators of the QC hardware. This raises questions about the security of intellectual property (IP) and creates a business case around providing secure access to quantum computing for high-stakes calculations. In contrast BQC[4] offers a way to protect IP such that security is guaranteed by BQC principles. This primitive, relying on the submission of jobs and data to a high-performance QC center via quantum teleportation in a QIN, can secure both the transfer and the execution of algorithms and data against any third parties, including the operators of the QC center.

Apart from BQC applications the use of the proposed QIN architecture, world-wide Quantum Key Distribution (QKD) will be made possible without the need for trusted nodes. In contrast to classical encryption techniques, QKD provides an information-theoretically secure way of symmetric encryption with one-time pads. The latter can be safely distributed by the quantum information network. In such a QIN, where QKD is implemented via channels that are able to transmit continuous entanglement between the endpoints, many of the hardware attack points in prepare-and-measure QKD can be avoided [5]. This paves the way for end-to-end-encrypted communication based on physical principles and proven security, as they are envisioned in future 6G or 7G standards [6].

Another potential use case for the QIN can be the distribution of entanglement over a global network enables also many other applications such as entangled quantum sensors , e.g., for clock synchronization [7,8], telescope networks [9–12] or the estimation of linear functions of private local parameters [13]. In addition, entangled quantum sensors allow to suppress noise via spatial filtering (noisy distributed quantum sensing [14,15]), enabling higher precision and both more resource-efficient and more resilient measurements. Furthermore, comparison of different entangled sensor signals can be performed without revealing private data from local sensors [13,16–18].

Current demonstrations of quantum communication feature mostly terrestrial implementations or single satellite links, which are challenging to scale to simultaneously provide long distances and high ebit rates. The fundamental task of exchanging quantum states between a satellite and a ground station has already been demonstrated, especially by the satellite missions Micius [19,20] and Jinan-1 [21]. However, for entanglement distribution, these demonstrations required large optical telescopes with mirrors of 1.2 m and 1.8 m diameter to achieve entanglement rates of 1.1 ebit/s [20] after postselection. Previously proposed architectures for global entanglement distribution [22–26] remain at the stage of feasibility studies, and none yet offers a steady, high-ebit-rate connection between many flexible network endpoints.

The satellite-based quantum network presented here is designed to enable secure access to these capabilities for a wide range of companies. A global QIN will facilitate wide adoption of quantum computing (QC) usage in addition to the ability to enable secure communication. We detail below a concept of such a QIN starting from required entanglement transfer rates which would be available on hundreds of such paths running in parallel, providing different connections between users and computing centers across the world.

# 3 Results

## 3.1 Network Requirement for Blind Quantum Computing

The fundamental design point for the QIN is the required network capacity and transfer rate for entanglement. With today’s most common blind quantum computing (BQC) schemes relying on measurement-based QC [27,28], where on the order of 10 to 100 qubits are needed to represent one quantum gate, certain industry-relevant computationally complex tasks with shallow circuits can be addressed in a blind way as soon as on the order of 10 million qubits can be sent per run. For example, Ref. [29] claims that Gibbs free energy profiles, which are important for prodrug activation in modern drug research, can be determined with only $10^3$ logical qubits and $10^5$ Givens-SWAP gates using a hybrid quantum-classical approach. Hence, for a blind implementation of this algorithm, about 1-10 million qubits need to be sent. Assuming that the connection time for a single run (execution of a single quantum circuit and consecutive measurement) should not exceed the order of 20 minutes, such that the total calculation time for a computation of several hundred runs does not exceed the order of few days, we require a rate of at least 10 kebit/s to achieve these 10 million entangled bits (10 Mebit) per run. The quantum communication overhead of the universal measurement-based BQC paradigm of [27,28] can be reduced by novel or prospective protocols offering physical, information-theoretic security only selectively and partially. For example, in *partial* blind quantum computation [30], only a particularly privacy-sensitive sub-circuit of limited depth of a larger computation is fully concealed, while for the remainder solely the quantum data is protected by quantum homomorphic encryption [31]. *Selective* blind quantum computation [32] instead drastically reduces communication requirements by considering blindness with respect to which one among a known limited set of possible computations is performed. Therefore, carefully choosing the level of data security would allow to tackle large problems then outline above with the 10 kebit/s entanglement rate.

Whereas the required quantum resources (ebits) for the secure transmission of classical data (bits) via a QIN cannot be reduced arbitrarily due to the Holevo bound [33], there is no equivalent fundamental bound that would prevent improvements of the corresponding quantum algorithms. The latter could yield a significant reduction of the required qubit numbers and circuit depth and would thereby enable further compute- or data-heavy BQC tasks such as molecular binding energy calculations, database search, or Shor’s algorithm [34,35]. Such algorithmic improvements can indeed be expected in the future, given the recent progress in quantum algorithm development. For instance, the number of logical qubits for implementing Shor’s algorithm has already decreased by a factor of ~3 between 2021 [34] and 2025 [35], and in the context of quantum chemistry, an improved ground state preparation scheme can reduce the circuit depth even by a factor up to $10^6$ as compared to adiabatic ground-state preparation [36].

Consequently, to allow the outlined practical utilization of the BQC by many users and at various locations to reach quantum computing centers all over the world, the network needs to allow for flexible connections and large distances between network endpoints. At the same time, it should allow a direct user connection, or at least connect distribution hubs without the need of building dedicated point-to-point fiber infrastructure, which is the current level of technical demonstrations in metropolitan networks [37–39].

To enable the use cases mentioned, the QIN has to provide on-demand, scheduled global availability of entangled photons serving as ebits, which in particular means as a viable first-generation network:

- Ebit rate between network endpoints of at least 10 kebit/s
- Operation 24/7
- User access with economically-sized telescopes with an aperture below 20 cm in diameter
- Distance between endpoints more than 500 km
- Possibility of inter-continental access for users to quantum computing centers, e.g., 9000 km distance for Europe – US and Europe – Asia connections
- Flexible connectivity to multiple endpoints via non-trusted nodes
- Ability to reliably transmit single photons while preserving the photon state from and to a network endpoint
- High quantum state fidelity >0.99 (potentially after entanglement distillation)

## 3.2 Market Potential

In theorical assessment of market potential of entanglement distribution for BQC the yearly overall network capacity for the proposed quantum information network can be estimated to $10^{14}$ ebits, or 10 million BQC jobs submitted, assuming that the network is constantly operating with 10 kebit/s end to end rate, network nodes maintain constant links to 4 neighboring nodes and 1% of theoretical capacity is available. Assuming a total cost per satellite (including launch) of $10^6$ € and a lifetime of 5 years per satellite would require $2 \cdot 10^9$ € per year to maintain the constellation. This means that the proposed network would reach a break-even point when charging roughly 200 € per BQC calculation for the connection – corresponding to current price tags of $10^7$ AI tokens with state-of-the art models. This is a factor of four smaller than what current price tags of pure quantum computer hardware usage (100 €/min) costs.

We note that our network concept is scalable by a factor of 100 – 10,000 by, e.g., frequency multiplexing, but this will require significant further advances in the integration of quantum memories and auxiliary quantum hardware, allowing to store millions of ebits on a satellite.

## 3.3 Basic Concept of VLEO QIN

We are proposing a very-low-Earth-orbit (VLEO) satellite constellation (Figure 1A) to fulfil the requirement of direct user access with reasonable-cost telescopes. Each satellite in the constellation acts as a full quantum stack quantum repeater node with means of generating entangled photon pairs, storing them, establishing entanglement by Bell-state swap operations as well as means of distributing entangled photons to similar neighboring nodes. The VLEO orbit critically addresses the problem of signal attenuation on the link channel as well as reducing the roundtrip time, which minimizes the requirements on quantum memory storage time and the overall number of quantum memories required on a satellite. The key parameters of our network concept to achieve the requirements outlined above – especially distances up to 9000 km – are listed in Table 1 and are based on calculations in the Methods Section. We note that the proposed set of parameters is just an illustration for one possibility to achieve the required rates, but the scheme can be adapted flexibly to account for technical developments and barriers in individual components. In the following sections, we discuss the underlying network architecture as well as the challenges for the hardware components.

*Table 1 Key parameters of our proposed QIN*

| Parameter | Specification |
| --- | --- |
| Node-to-node distance | 300 km – 560 km |
| Photon wavelength | 1550 nm |
| Telescope aperture diameter | <20 cm |
| Entangled photon pair generation rate | >11 MHz |
| Memory storage time | >22 ms |
| Memory capacity | >33,000 qubits |
| Memory efficiency (read, write, store for 3 ms) | 95% |
| Bell-state swap probability | 75% |
| End-to-end Entanglement rate | 10 kebit/s |

The parameter specifications summarized above are based on considerations concerning challenges in the following domains:

**Entangled photon pair generation:** Most photons are lost when sent from one satellite to a neighboring satellite. In a constellation with telescope aperture diameter <20 cm and node-to-node distance ≥300 km, less than 1% of the photons arrive, such that an entangled photon pair generation rate of more than 1 MHz is necessary solely to compensate this loss while maintaining the 10 kebit/s rate. As such, the distance between neighboring satellites is decisive for the entangled photon pair generation rate, and a VLEO constellation is very beneficial.

**Memory capacity:** The memory capacity is mainly determined by the generation of photon pairs and the round-trip time of light between two neighboring satellites. As a consequence, the distance between neighboring satellites is decisive also in this case.

**Memory efficiency and Bell-state swap probability:** In general, a network with intermediate satellites every 300 km leads to higher entanglement rates than a direct connection over 9000 km if memory efficiency × Bell-state swap probability >0.26 (see Methods). Therefore, a network with smaller memory efficiencies can also be worthwhile at the expense of a higher photon pair generation rate and an increased memory capacity.

## 3.4 Satellite Quantum Communication Node

The satellite quantum communication nodes (SQCNs) are presenting the main technological challenge in the implementation of the network. Each SQCN (Figure 1C) will be equipped with high-rate entangled photon pair sources (EPS), quantum memories (QMEM), Bell-state swap Devices (BSWAP), Entanglement Distillation/Error correction (QDIS), Variable Photon Delay (VPD), Quantum Frequency and/or Bandwidth Conversions (QFBC), single photon detectors, and absolute laser references.

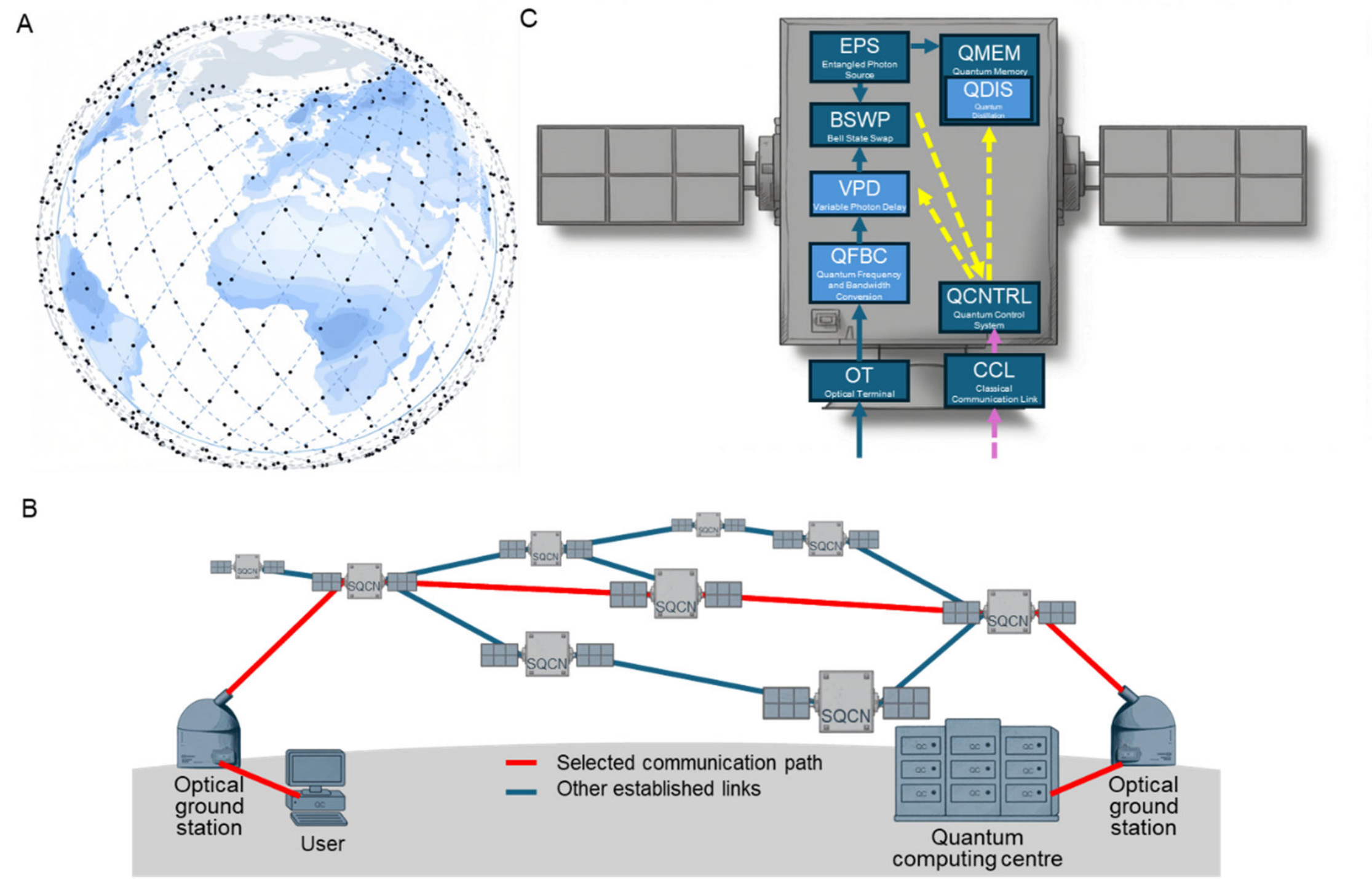

*Figure 1 A) Satellite constellation with very low earth orbits to allow high availability of SQCNs and coverage to QIN B) Connection model of user-to-QC via ground station, using three satellite quantum communication nodes (SQCN) through a ground station in the vicinity of a user with a suitable user terminal. Blue lines: possible quantum communication links; red lines: established quantum communication link. C) Overview of components of the quantum stack in each SQCN. Each SQCN contains multiple optical terminals for simultaneous connectivity to neighboring SQCNs or ground stations. For each of the connections, a full quantum stack will be required.*

Furthermore, the satellite will require a multitude of advanced auxiliary components to facilitate operation. Most prominent are ultra-precise time synchronization, multiple optical telescopes (OT) with independent pointing ability and Doppler shift compensation systems, precise attitude and orbit control systems as well as classic communication links (CCL) as network control layer.

## 3.5 Satellite Constellation

In a possible satellite configuration in VLEO, the satellites are located on a 300 km orbit with an approximate spacing of 300 km. This leads to roughly 140 satellites per plane around earth and ~70 planes to cover the circumference, yielding approximately 10,000 satellites in total. At this orbit, satellites have an approximate velocity of 7.7 km/s and are in visible range above an elevation angle of 30°with respect to a ground station for about 2.1 min (see Methods). At any time, more than eight satellites are visible to any ground station above such an elevation angle. The link distance to the ground station varies from ~560 km at 30° elevation above horizon to 300 km in the zenith.

The entanglement network management follows the main idea of quantum repeaters [40] and other satellite-based entanglement distribution proposals [22–26] and thus contains two parts: (i) entanglement generation and verification between neighboring SQCNs and (ii) entanglement distribution for establishing entanglement between selected end nodes, e.g., ground stations (Figure 1B). However, instead of looking at a single connection between two fixed end nodes, we consider a complete network where connections between arbitrary end nodes can be established within short notice and even in parallel. In addition, our concept is based on BSWAPs for post-selecting successful entanglement generation, allowing an operation without quantum-non-demolition measurements.

## 3.6 Entanglement Generation Between Neighboring Nodes

The probability of a successful generation of entanglement between neighboring nodes is enhanced by a post-selection process based on BSWAPs. Each satellite acts as sender and receiver and builds up entanglement to all neighboring SQCNs: On the sender SQCN-s, the on-board EPS produces a pair of entangled photons. While one of these is locally stored in a quantum memory, $QMEM_{raw}$, the other one (signal photon) is sent to a neighboring receiver SQCN-r. On SQCN-r, another pair of entangled photons is created and a BSWAP is performed on one photon of that pair and on the received signal photon. If the BSWAP is successful, SQCN-s is informed that its stored photon and the remaining photon of the receiver pair are entangled and both are stored in another local quantum memory, $QMEM_{sifted}$. Otherwise, they are both discarded. The same operations are performed between ground stations and accessible satellites.

Importantly, all previous steps are constantly repeated to build up and continuously refresh a high-fidelity buffer of ebits for entanglement distribution in the $QMEM_{sifted}$ of all SQCNs.

## 3.7 Entanglement Distribution

The following schemes for entanglement distribution within the network across multiple SQCNs pose varying constraints on memory capacities, storage times, and connection distances.

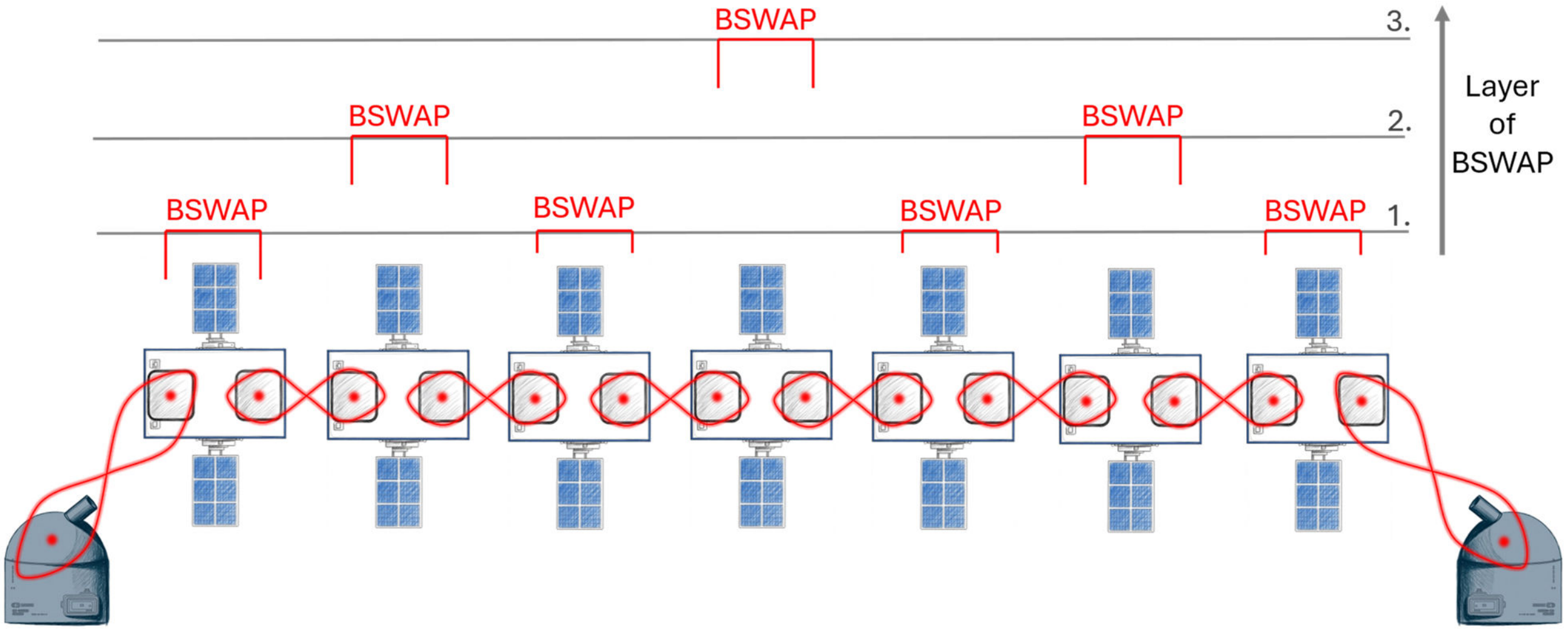

*Figure 2 Example of establishing an end-to-end connection via Bell-state entanglement swaps (BSWAP). For longer chains of satellites, it can be advantageous to perform the BSWAP not simultaneously but in a nested way similar to [22]. First, entanglement swaps on every second satellite are performed. If successful, BSWAPs on every second remaining satellite are performed. If not successful, only BSWAPs on the affected subbranch have to be repeated.*

**Elementary approach:** BSWAPs are performed simultaneously on all intermediate satellites along a desired connection and the results are communicated to the network control, which informs the two endpoints for which attempts all BSWAPs were successful. This scheme is suitable for short connections yielding fast entanglement distribution with less demands on storage times.

**Nested approach:** BSWAPS are executed in a cascaded manner. For the specific connection, SQCNs are assigned to different layers (see Figure 2). On higher layers, the BSWAPs are only executed on SQCNs for which the corresponding child nodes successfully established entanglement. This concept leads to a higher success rate of entanglement distribution since if a BSWAP on any satellite fails, not all BSWAPs on all satellites have to be repeated. However, it requires more classical communication than the elementary approach and longer storage duration on all SQCN based memories.

**Multi-path approaches:** In general, it is also possible to use several paths through the network connecting the desired end users in parallel assuming longer storage time for entangled photons between satellites and ground stations.

Our approach to overcome current satellite quantum link limitations and to achieve on-demand ebit rates beyond 10 kebit/s relies on SQCNs as well as ground stations comprising a highly integrated full-stack quantum hardware. The main components and their key specifications are described below. In the Methods sections the calculations are detailed.

## 3.8 Optical Link

The main photon loss mechanism in optical free-space communication arises from the beam divergence during light propagation [19]. For a Gaussian beam at the telecom wavelength of 1550 nm emitted from a telescope with aperture diameter ~20 cm, the Rayleigh length is at the order of 20 km $\ll$ 300 km, resulting in a large divergence of the beam. The basic optical free space links with a sender and receiver telescope of 20 cm diameter will exhibit ~-26 dB losses at 560 km distance (30° elevation) due to beam widening, neglecting further losses due to atmospheric absorption, or other beam attenuation factors like pointing/tracking errors or losses in optical components at the telescopes. At the zenith the losses reduce to ~-20 dB analogously to inter-satellite optical links with distance 300 km.[1]

As such, the inter-satellite distance is the main parameter which increases the necessary entangled photon pair generation rate and the required memory storage capacity if the efficiencies of the memory operations and the Bell-state swap are above a certain threshold.

To enable flexible routing, each satellite will have to establish optical links with four of their neighbors and potentially the ground at any time, switching link every few minutes, as the satellites move along their orbital tracks. This requires multiple optical tracking telescopes on each satellite, which are able to rapidly acquire and maintain links with moving targets, with limited possibility of using the satellite attitude control itself. In addition, each optical link will require a precise Doppler compensation corresponding to the relative motion of each specific link.

## 3.9 Ground Station Configuration

Since space-to-ground connections involve an optical path through the atmosphere of the Earth, additional losses arise [19,20]: absorption is independent of the telescope dimensions but depends on the length on the optical path, where losses amount to a minimum of ~0.5 dB for clear sky at 1550 nm for the zenith [41] while becoming larger for smaller elevation angles. Moreover, atmospheric turbulences disturb the wave front of the signal, in particular at low elevations and close to buildings [42]. In this context, downlink setups are preferred over uplink because the high angular velocity of satellites makes pre-distortion of uplink signals ineffective, as turbulence probed by a beacon laser would not match the signal’s path [42]. Ideally, one would position the ground stations at locations with free sight, low average cloud coverage, and few urban structures, i.e., low light pollution [41]; however, to be truly practical, end user telescopes will require sophisticated temporal, spatial and wavelength filtering. All this will require technical advances on adaptive optics and timing solutions for optical links.

Another major challenge is the satellite movement, limiting the time of link availability for a single satellite to roughly 2 minutes. During this period, the ground station has to track the signal of the satellite and may not lose it along its path. For this reason, one requires a precise pointing, acquisition, and tracking (PAT) system [19], which should be operated fully automatically.

The quantum communication node on the ground station provides an interface to a quantum input terminal, possibly using long-term memories and frequency/bandwidth converters. All of these components will need to be developed to a highly integrated standard with high ebit fidelities.

---

[1] We note that by choosing a wavelength of 800 nm, one could achieve similar parameters using 10 cm diameter telescopes.

## 3.10 Satellite Components and Quantum Stack

In the following, the most important components of the quantum stack on each satellite are detailed. Note that for each connection to a neighboring SQCN, the quantum stack needs to be duplicated.

***QMEM – Quantum Memory System:*** The quantum memory needs to buffer both photons for entanglement generation and entanglement distribution. As such, it is convenient to distinguish between a memory storing photons for entanglement generation between neighboring satellites called $QMEM_{raw}$ and a memory called $QMEM_{sifted}$ for entanglement distribution. The storage time for entanglement generation is defined by the photon roundtrip time between two neighboring satellites plus some additional processing time. For the 300 km distance between SQCNs (2 ms photon round trip time), a buffer size of 33,000 ebits with storage duration of 3 ms and memory efficiency of 95% of $QMEM_{raw}$ is sufficient to establish entanglement over distances up to 9000 km when assuming a BSWAP efficiency of 75%. For details on calculations, refer to the Methods. On average, around 74 photons per 1 ms of the generated photon pairs lead to a successful BSWAP and can therefore be used to distribute entanglement between end nodes (see Methods) In the elementary approach for shorter distances, the entanglement can be distributed immediately, leading to no further requirements for the QMEM. For a nested approach similar to [22,23], and an end-to-end distance of around 9000 km, a storage time of the magnitude of 22 ms and a capacity of the magnitude of 1630 photons for $QMEM_{sifted}$ are necessary.

***BSWAP – Bell-state Swap:*** To facilitate multi-SQCN connections, efficient BSWAP is crucial. Total efficiencies around 75% and higher are desirable, which requires ancillary photons [43] or non-linear effects [44] as well as precise synchronization of photon arrivals. Therefore, variable photon delays as well as deterministic EPS are mandatory for synchronisation. One important component of any BSWAP is the single-photon detector to enhance the overall system efficiency. Total efficiency improvements beyond 75% can be feasible development targets by using non-linear optic phenomena or efficient transduction to matter-based qubits.

***EPS – Entangled Photon Pair Source:*** Photonic quantum states used in the network are generated in the EPS on each SQCN. For example, using Spontaneous Parametric Down Conversion (SPDC) in pumped nonlinear materials produces time-energy entangled photon pairs. The EPS should generate deterministically in time (ps scale jitter [45]) photon pairs with well-controlled wavelengths, bandwidth, and entanglement state at high rates to ensure the desired ebit rates. Considering the above-mentioned parameters of QMEM storage time and efficiencies, BSWAP efficiencies and other contributing factors like optical link attenuation, an EPS has to generate photon pairs with a rate above 1.8 MHz to get a single-link SQCN ebit rate of 10 kebit/s. To achieve a similar ebit rate via multiple SQCNs, the decreased efficiency for the entanglement distribution step by the BSWAP requires the EPS to create entangled photon pairs at enhanced rates of 11 MHz for a connection distance of 9000 km.

***EDIS – Entanglement Distillation:*** In order to increase ebit quality and rate, measures of EDIS can be implemented. Quantum codes can enhance ebit rates by using more than a single photonic degree of freedom to encode qubits. Alternatively, or additionally, one can effectively minimize losses during free-space travel, as it is possible to encode the signal qubit into more than just a single photon. Since optical link losses are much higher than 50%, only loss-correcting codes requiring backwards communication to the source [46] are able to compensate for photon loss on the communication path.

***QFBC – Quantum Frequency and Bandwidth Conversion and Multiplexing:*** In a large QIN, multiple EPS sources, QMEM implementations, dispersion effects, as well as dynamic Doppler shifts caused by relative movement of receiver and sender motivate the necessity to correct single-photon properties by conversion. QFBC allows to modify certain photon properties (e.g., their frequency) without altering entanglement properties, therefore facilitates controlled multiplexing of quantum memory registers. Further, it enhances compatibility with different QMEM implementations, EPS, or BSWAP systems or enables lower transmission losses in a fiber-based distribution network behind the ground station or via optimized free-beam transmission. The key requirement of any conversion is to maintain the relevant photon state which carries the entanglement information. Unfortunately, conversion stages add significant efficiency losses to the single photon path and therefore have to be optimized.

***VPD – Variable Photon Delay:*** Photon arrival times for the QMEM and in particular for the BSWAP are critical. Since distances between SQCNs and to the ground stations are not constant, arrival times of photons at the receiver will be varying. To enable proper single-photon handling, VPDs are necessary to synchronize the Quantum Stack on the SQCNs. These have to dynamically delay photons by the order of hundreds of nanoseconds. Alternatively, photon generation in the EPS could be modulated in an adaptive manner to ensure precise arrival times.

***QCTRL – Quantum Control System:*** The Quantum Stack requires a high-precision control system to execute the required subsystem sequences. Photon timing in the entire network is in the order of ns to ps, which are very challenging timescales for electronic feedback control even on state-of-the-art FPGA systems. Furthermore, the QCTRL of each SQCN needs to be time-synchronized to the overall network, making high-performance time transfer solutions mandatory.

## 3.11 Network Control Layer

A classical network control and communication layer is necessary to manage the overall network functions such as distribution paths, scheduling, and crucially success signaling for entanglement generation and distribution. The latter imposes strong performance requirements to information round trip times since it directly affects performance parameters of the quantum stack. Network control schedules both local operations such as the communication about a successful BSWAP between neighboring satellites, as well as global operations such as the planning of the involved satellites for establishing an end-to-end connection. The classical network control layer can be global, decentralized or a combination and needs information about the position of the different satellites and the end users as well as the availability of entangled photon pairs between different satellites. It must have the ability to continuously match ground stations to visible satellites and plan optimal connection paths for multiple end-to-end connections and distribute the necessary information to the different satellites. Such a highly dynamical optical link operation calls for significant improvements in orbit control compared to the state of the art in VLEO in order to allow rapid link acquisition and precise timing. This will likely involve the need for better spatially- and temporally-resolved data for thermosphere density and winds, as well as ionosphere corrections for global navigation satellite systems (GNSS) in orbit.

# 4 Discussion

In the next two decades, powerful Quantum Computer hardware will be available within specific compute infrastructure. Here, we present a first vision how to achieve a necessary backbone of quantum communication infrastructure to give access to this QC hardware to a wide user base using quantum communication. Our consideration demonstrates that the first step, a high ebit rate between neighboring SQCN, is the hardest. Once this is achieved, a scaling up to distances of 9000 km only requires the increase of entangled photon pair generation rate and memory capacity of one order of magnitude.

The concept offers a first approach to the technological and conceptual challenges assuming some basic constraints, mainly:

- Availability of solutions for quantum hardware like
  - 10k register Quantum Memory System with storage time in the tens of ms
  - >10 MHz Entanglement Pair Generation suitable for free space transmission
  - >75% Bell-state Swap efficiencies for entanglement distribution
  - Multi-qubit quantum computers with photonic ebit interconnect
  - User terminals with the ability to set and read quantum states and connect to provided ebits
- Availability of powerful algorithms for network connectivity and control
- Further development of applications with quantum advantage, such that industry-relevant use cases become feasible
- Technical and financial requirements in the space-related sector
  - Cheap deployment of satellite constellation in VLEO
  - Novel techniques for VLEO satellites to keep their orbits for several years
  - Favorable scaling of manufacturing cost for large number of satellite nodes
  - High-precision pointing accuracy of the satellites and the optical ground stations

The QIN concept presented here therefore hinges on a multitude of necessary development leaps. Significant parts and building blocks for this communication infrastructure are only conceptionally developed and will require a strong push for realization or maturation. We like to present the following incomplete list.

- ***Significant increase in number of registers of quantum memory as well as their fidelity:***
  Similar to the scaling roadmap for quantum computer hardware, quantum memory development has to advance the number of registers by orders of magnitude and the fidelity and storage duration significantly compared to the current state of the art. Further, basic means of using multiple registers to store a number of incoming photons and selectively release them are not established on a considerable TRL yet.
- ***Development of reliable high-performance lasers and light control systems for quantum application in space:***
  The majority of the technologies of the quantum stack discussed here, spanning from entanglement generation over frequency conversion, quantum memories, and quantum computing hardware require a range of laser sources locked to atomic resonance and to be modulated efficiently in the power, time and frequency domain. These requirements are unique for quantum systems and are major drivers for system complexity.

- ***Joint understanding and alignment on optical wavelengths, bandwidth and entanglement modes for single photons in the network:***
  Current implementations of the Quantum Stack are exploring a multitude of implementations and quantum systems based on diverging technologies. Each of them has its own technical implications and consequences in particular on wavelengths used for the single-photon path as well as for the auxiliary devices driving the system. Both are usually defined through the choice of the atom energy levels used in the quantum systems and are not available as a degree of freedom for engineering. At the other end of the technology development for communication infrastructure, the industrial-scale availability of telecom-wavelength optical equipment and the associated depth of ability as well as scalability and availability of components is a critical constraint. For this reasons, main parameters such as the wavelength of the network have to be chosen to be compatible with different hardware components, preferably in regard to existing standards and equipment. Moreover, converters, in particular, frequency converters to obtain hardware compatibility have to be developed providing a sufficiently high efficiency.
- ***Authenticated Classical Channel:***
  In particular for QKD applications quantum communication protocol requires a parallel classical channel secured against man-in-the-middle attacks. While information-theoretically secure authentication schemes exist in principle, their integration into space-qualified, low-latency link layers—particularly for intersatellite links with constrained onboard processing—remains an open engineering challenge [47].
- ***Precision Time Synchronization:***
  Similar to the requirements of petabit/s classical networks, QIN-based communication requires ultraprecise timing of network nodes. Entanglement-based protocols impose strict coincidence windows on the order of nanoseconds or less, requiring time synchronization across geographically separated nodes far beyond the capabilities of standard GNSS-disciplined oscillators. These can be achieved only by distributed next-generation atomic clocks and advanced time distribution technologies. Achieving and maintaining sub-nanosecond synchronization in a dynamic satellite constellation, subject to Doppler shifts and link interruptions, represents a significant unresolved systems engineering problem [48].
- ***BSM Result Transmission and Feedforward:***
  Bell-state measurement results must be classically communicated to remote nodes within the coherence time of the quantum memories involved, imposing stringent latency bounds on the feedforward channel. Quantitative latency budgets for this link are not yet well-established in the context of satellite-based repeater architectures, and meeting these requirements over variable-delay space-ground links remains an open problem [49].
- ***Distributed Network Management:***
  Operating a multi-node quantum network requires real-time monitoring of quantum-layer metrics—efficiency of entanglement distribution, memory efficiency, etc.—and their integration into adaptive routing and resource allocation algorithms. Scalable orchestration frameworks that can manage entanglement distribution across heterogeneous nodes and link types, analogous to Software-Defined Networking (SDN) paradigms in classical networks, are still in early development [50].
- ***Pointing, Acquisition, and Tracking (PAT):***
  Free-space quantum links demand highly precise optical alignment between rapidly moving platforms, with beam divergences that leave little margin for pointing error. As our architecture targets satellites in VLEO, the elevated angular velocities and correspondingly short contact windows impose particularly stringent demands on acquisition and tracking speed. Current PAT systems for satellite and ground station systems must therefore be further miniaturized and hardened for the thermal and vibrational environment of small satellite buses while simultaneously meeting these tightened acquisition time requirements [51].
- ***Daylight operation of the VLEO network for a 24/7 availability:***
  For some of the aforementioned use cases, a 24/7 availability of the VLEO network is mandatory. However, one of the largest challenges in quantum communication between satellites and ground is to enable them not only at night-time but also at daylight, when the signal-to-noise ratio is very low due to the background light of the sun. Indeed, in this case the sunlight easily masks the single photons carrying the required quantum information and the ebit rate decreases substantially. To overcome this challenge, technological progress has to be made in the following areas:narrow-banded photon sources that enable to filter out the sunlight more easily,
  - detectors with low timing jitters for temporal mode filtering,

- spatial filtering via single- and multi-mode fiber, and
  - active daytime noise suppression and advanced adaptive optics techniques to mitigate atmospheric turbulence and to filter out stray light.

On the ground, free space quantum key distribution has already been demonstrated during daytime (see, e.g., [52] for a 20 km distance). However, most of the related experiments could only be performed under certain conditions, such as channel losses of magnitude of ~20 dB (e.g., [53]) or during the late afternoon [54]. Accordingly, many technological challenges have to be overcome to extend (i) these experiments to free-space links between ground and satellite or inter-satellite links and (ii) to adopt to the increasing demands not only of QKD, but of entanglement-based QINs. One potential approach might be incorporating more complex photon sources on ground than a satellite could carry in space (see, e.g., [55]) and operate in an uplink configuration to allow daylight operation to the proposed VLEO orbit without exceeding photon losses.

To tackle the need of the development of satellite-based QINs, a variety of programs and frameworks have been called into life already. In Europe and Canada, they involve three interlinked tiers: the European Space Agency (ESA), the European Commission, and national programs. ESA leads space segment development and qualification, while national entities contribute technology and mission components. An overview of the currently most relevant programs and frameworks is given in the Supplementary Information. Programs explicitly targeting entanglement distribution are highlighted throughout, as they signify the shift from QKD services to genuine quantum networking. While these programs present a required starting point for the scientific development towards a QIN, their funding amounts are far from what is required to enable a real implementation of such a network.

We are actively reaching out to the system developer, space industry, telecom network supplier, and the research community to join the effort in bringing the open challenges to the required attention and to start implementing ideas and solution concepts to jointly tackle the challenges.

# 5 Methods

## 5.1 Short description of basic satellite configuration considerations

***Number of satellites in orbit:*** The number of satellites in the constellation $n_{\text{sat}}$ is calculated by assuming every $d_{\text{sat}} = 300\text{ km}$ a satellite in an orbit at $h_{\text{orbit}} = 300\text{ km}$. With a radius of the earth $R_{\text{earth}} = 6371\text{ km}$, the number of satellites in one orbit is $n_{\text{orbit}} = 2\pi\,(h_{\text{orbit}} + R_{\text{earth}})/d_{\text{sat}} = 140$. To calculate the number of orbits required, we consider the distance between the orbits at the equator level to be equivalent to the distance between the satellites within one orbit. Hence, the number of orbits to cover earth is $N_{\text{orbit}} = n_{\text{orbit}}/2 = 70$ and the number of satellites to cover the entire constellation is $n_{\text{sat}} = n_{\text{orbit}} \times N_{\text{orbit}} \approx 10{,}000$.

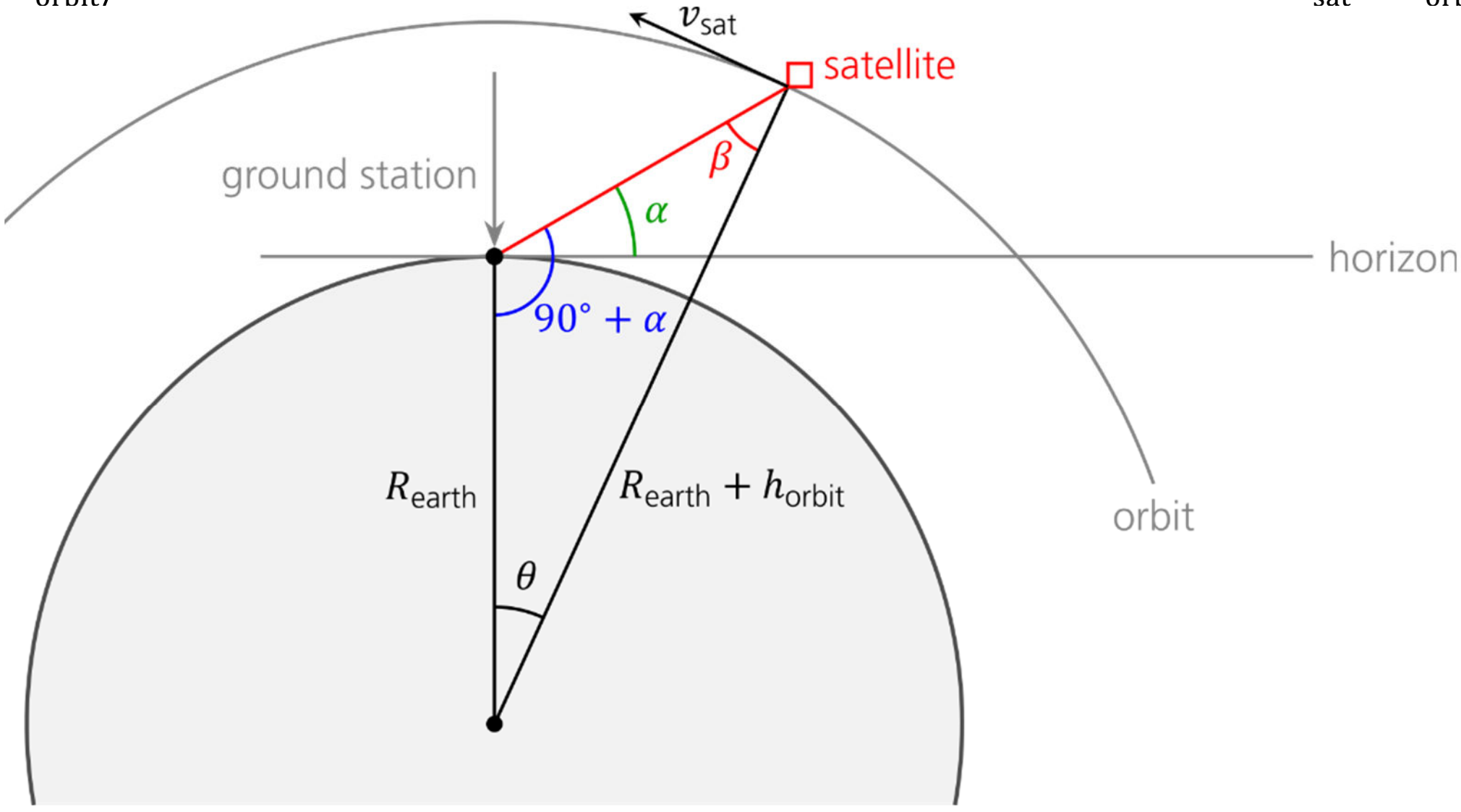

*Figure 3 Sketch of satellite and ground station configuration for geometry estimation*

***Distance of satellites to ground station at communication link establishment:*** We assume, that due to environmental restrictions, useful communication links between the ground station and the satellite can be established starting at an elevation angle of $\alpha = 30°$ of the satellite against the horizon of the ground station. The distance of satellites when connecting to the ground station $d_{\text{Sat,max}}$ during its fly-over strongly depends on the elevation above horizon. At an elevation angle $\alpha = 30°$ the central angle is $\theta = 180° -$ $(90° + \alpha) - \beta$. With $\beta = \arcsin(\cos(\alpha)\, R_{\text{earth}}/(R_{\text{earth}} + h_{\text{orbit}})) = 55.8°$, $\theta = 4.19°$. The distance of the satellite at $\alpha = 30°$ above the horizon therefore yields $d_{\text{Sat,max}} = (R_{\text{earth}} + h_{\text{orbit}}) \sin(\theta)/\sin(90° + \alpha) = 563\text{ km}$

***Connection duration to the ground station:*** The duration of connection of the SQCN is dependent on the satellite speed in the orbit $v_{\text{sat}} = \sqrt{Gm_{\text{earth}}/(R_{\text{earth}} + h_{\text{orbit}})} \approx 7700\text{ m/s}$ and the arc length of the orbit in visible range $l_{\text{orbit}} = 2(R_{\text{earth}} + h_{\text{orbit}})\,\theta = 978\text{ km}$. The total connection/fly-over time above a ground station is $t_{\text{GS}} = l_{\text{orbit}}/v_{\text{sat}} \approx 2.1\text{ min}$

***Simplified optical link efficiency estimation:*** Link losses stemming from geometric considerations of optical beams are dominant compared to losses stemming from adsorption effects, pointing errors, and other loss components. Therefore, the simplified link efficiency $\epsilon_{\text{link}}$ considers only geometric losses and is estimated assuming a single photon wavelength $\lambda_{\text{SP}} = 1550\text{ nm}$ and a telescope radius at sender $r_{\text{sender}} = 0.1\text{ m}$ and receiver $r_{\text{receiver}} = 0.1\text{ m}$. The Rayleigh length $\text{r}_{\text{rayleigh}} = \pi\, r_{\text{sender/receiver}}^2/\lambda_{\text{SP}} \approx 20\text{ km}$ and therefore the beam width at the receiver $r_{\text{SP}} = r_{\text{sender}}\sqrt{1 + (d_{\text{sat}}/r_{\text{rayleigh}})^2}$, which causes a simplified link efficiency of $\epsilon_{\text{link}} = 1 - \text{e}^{-2r_{\text{receiver}}^2/r_{\text{SP}}^2} = 0.00905 \approx -20,4\text{ dB}$.

## 5.2 Nested protocol for entanglement distribution over $d_{\text{AB}} = 9000$ km

In the following we describe a nested protocol to generate 10 kebit/s between two end nodes A and B over a total distance of $d_{AB} = 9000$ km with the help of a network of SQCNs with satellites every $d_{\text{SQCN}} = 300$ km. We give a rough estimation of the necessary parameters based on simplified assumptions:

- Alice and Bob are at zenith below SQCNs and are connected via in total $\#\text{SQCN} = 31$ satellites neglecting the curvature of the earth.
- Photon loss models the loss of quantum states.
- We use the following parameters for our simplified model
  - $\varepsilon_{\text{LINK}}$: success probability that we can send a photon over $300\text{ km}$. This is mainly determined by the geometric loss. For our example calculation we use $\varepsilon_{\text{LINK}} = 0.00905$.
  - $\varepsilon_{\text{SWAP}}$: success probability of a Bell-state measurement including detection errors, losses at optical components, etc. For our example calculation we use $\varepsilon_{\text{SWAP}} = 0.75$.
  - $\varepsilon_{\text{inout}}$: success probability to couple a photon in and out of the memory. We “apply” this error always when we couple a photon out of the memory. For our example calculation, we use $\varepsilon_{\text{inout}} = \sqrt{0.95}$
  - $\varepsilon_{\text{QMEM1ms}}$: success probability that a photon inside the memory is still there after 1 ms. The probability of a photon still existing in the memory decays exponentially. For our example calculation we use $\varepsilon_{\text{QMEM1ms}}^3 = \sqrt{0.95}$.
- We define as target rate $R_{\text{AB}} = 10\text{ kebit/s} = 10\text{ ebit/ms}$ the rate of success messages sent to Alice and Bob. In general, photons in Alice’s and Bob’s memory will also be lost due to $\varepsilon_{\text{inout}}$ and decay of the memory. However, the total loss at the ground stations depends on the exact classical communication channel (is there a central management node and where), and consequently, when the photons are actually used. In addition, we assume that the memories on ground will allow more storage capacity and memory lifetime than the ones in space.
- For simplicity, we assume that a request defining the necessary number of ebits and starting time had been sent beforehand to a central processing unit, which then determined the actual path and informed all involved SQCNs about their role.

The time frame of the protocol is determined mainly by two different timescales. The time light needs to travel from one SQCN to a neighboring SQCN is $t = 1\text{ ms} = d_{\text{SQCN}}/c_{\text{light}}$. This usually determines when we can proceed with the next step of the protocol. The other time frame is the repetition rate, that is, how fast a single step of the protocol is repeated. Different steps in the protocol have different repetition rates. The slowest repetition rate is the one of sending the final success messages to the end users; this happens on average every $0.1\text{ ms}$. The fastest processes are photon pair generation and consecutive Bell-state measurements to verify (beside other functionalities) the arrival of a photon, which happens (depending on the other parameters) faster than every $0.1\text{ ms} \cdot \varepsilon_{\text{LINK}} = 0.0009\text{ ms}$. Some process steps in the nested approach need to wait until success messages from two different SQCNs arrived. If Alice and Bob wait $1\text{ ms}$, then on average 10 success messages arrived. Success messages sent to SQCNs on the different nesting levels arrive with a much higher rate. Thus, we assume a waiting time of $1\text{ ms}$ is enough to more or less guarantee that the necessary success messages arrived.

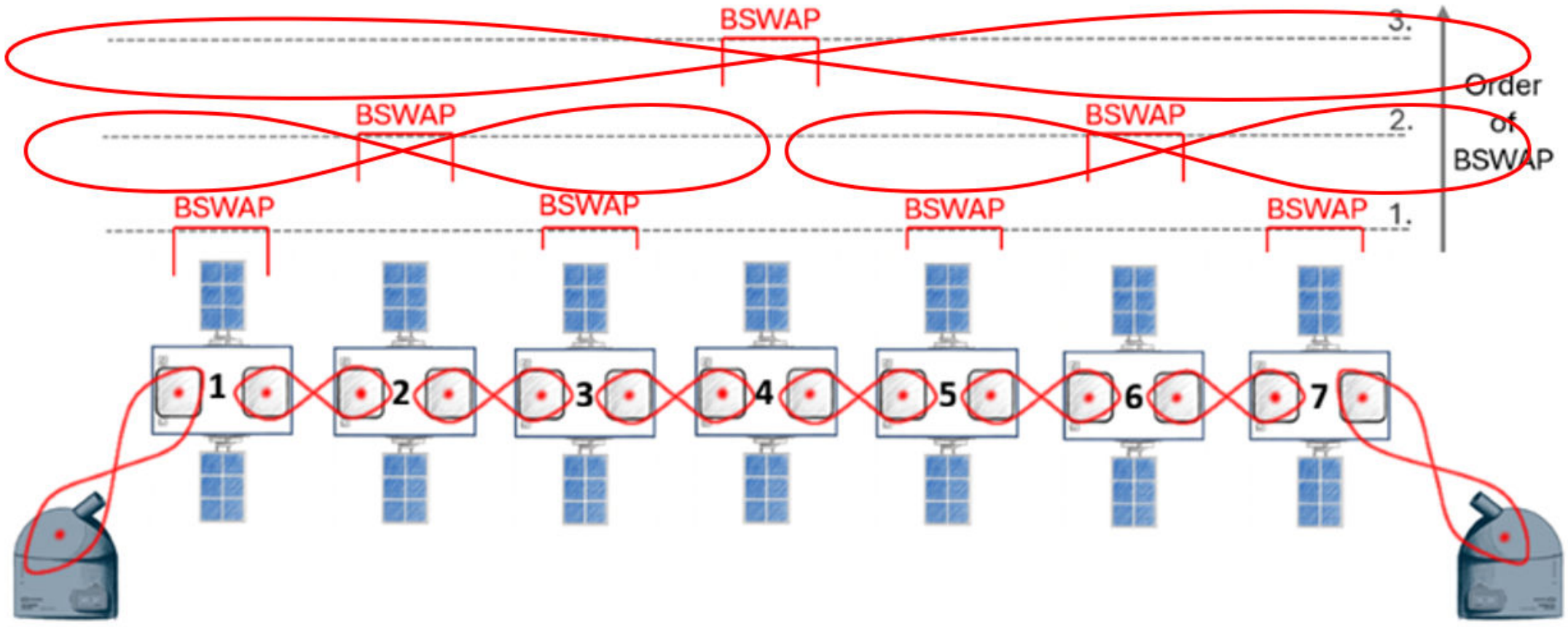

*Figure 4 Example of a nested approach with $\#SQCN = 7$ and $L = 3$ nesting steps. SQCN 1 and 3 send success messages to SQCN 2. SQCN 5 and 7 send success message to SQCN 6. SQCN 2 and 6 send success messages to SQCN 4, which informs the end user of successful entanglement distribution.*

***Nested entanglement distribution protocol over a total distance of $d_{AB} = 9000\ km$:*** The entanglement distribution across the 31 satellites is nested on $L = 5$ layers. The protocol is executed in the following steps:

- $t = 0$ ms: All SQCNs start to generate entangled photon pairs with rate $R_{\text{eps}}$ and store one photon of each pair in $\text{QMEM}_{\text{raw}}$, sending the other to a neighboring SQCN.
- $t = 1\ \text{ms} = d_{\text{SQCN}}/c_{\text{light}}$: Photons arrive at the neighboring SQCN with a success probability $\varepsilon_{\text{LINK}}$. The neighboring SQCN also generates a photon pair and performs a Bell-state measurement. On average, the Bell-state measurement gives positive feedback with rate

  $$R_{\text{gen}} = R_{\text{eps}} \cdot \varepsilon_{\text{LINK}} \cdot \varepsilon_{\text{SWAP}}.$$

  The measurement outcome is communicated back to the sending SQCN. Photons corresponding to a positive measurement outcome are (further) stored in the memory.
- $t = 2$ ms: Earliest time feedback from the neighboring SQCN can arrive.
- $t_{l=1} = 3$ ms or earlier: The SQCN has successfully exchanged several pairs of entangled photons with its predecessor- and successor SQCN. SQCNs at the lowest nesting level $l = 1$ start to perform Bell-state measurements. Photons are lost due to write into and readout from the memory ($\varepsilon_{\text{inout}}$), decay of the memory ($\varepsilon_{\text{QMEM1ms}}$ exponential decay per 1ms) and limited success probability of the Bell-state measurement. As a consequence, SQCNs at the lowest nesting level $l = 1$ send a success message to SQCNs at nesting level $l = 2$ with a rate approximately given by

  $$R_{l=1} = R_{\text{gen}} \cdot \varepsilon_{\text{SWAP}} \cdot \varepsilon_{\text{inout}} \cdot \varepsilon_{\text{QMEM1ms}}^{3}$$

- $t_{l=2} = 5\ \text{ms} = t_{l=1} + d_{\text{SQCN}}/c_{\text{light}} + 1\text{ms}$ or earlier: Several success messages from SQCN at level $l = 1$ have arrived and SQCNs at level $l = 2$ start to perform Bell-state measurements. SQCNs at this level send success messages with a rate approximately given by

  $$R_{l=2} = R_{l=1} \cdot \varepsilon_{\text{SWAP}} \cdot \varepsilon_{\text{inout}} \cdot \varepsilon_{\text{QMEM1ms}}^{5}$$

- $t_{l=3} = 8\ \text{ms} = t_{l=2} + 2 \cdot d_{\text{SQCN}}/c_{\text{light}} + 1\text{ms}$ or earlier: Several success messages from SQCNs at level $l = 2$ have arrived and SQCN at level $l = 3$ start to perform Bell-state measurements. SQCNs at this level send success messages with a rate approximately given by

  $$R_{l=3} = R_{l=2} \cdot \varepsilon_{\text{SWAP}} \cdot \varepsilon_{\text{inout}} \cdot \varepsilon_{\text{QMEM1ms}}^{8}$$

- $t_{l=4} = 13\ \text{ms} = t_{l=3} + 2^2 \cdot d_{\text{SQCN}}/c_{\text{light}} + 1\text{ms}$ or earlier: Several success messages from SQCNs at level $l = 3$ have arrived and SQCN at level $l = 4$ start to perform Bell-state-measurements. SQCNs at this level send success messages with a rate approximately given by

  $$R_{l=4} = R_{l=3} \cdot \varepsilon_{\text{SWAP}} \cdot \varepsilon_{\text{inout}} \cdot \varepsilon_{\text{QMEM1ms}}^{13}$$

- $t_{l=5} = 22\ \text{ms} = t_{l=4} + 2^3 \cdot d_{\text{SQCN}}/c_{\text{light}} + 1\text{ms}$ or earlier: The last SQCN at level $L = 5$ performs the last Bell-state measurement and sends a success message to the end users with a rate approximately given by

  $$R_{l=5} = R_{l=4} \cdot \varepsilon_{\text{SWAP}} \cdot \varepsilon_{\text{inout}} \cdot \varepsilon_{\text{QMEM1ms}}^{22} = 10/\text{ms}.$$

According to this protocol, we can determine the necessary key parameters in the following way:

***Entangled photon pairs generation rate $\boldsymbol{R}_{\textbf{eps}}$:*** Following the consideration of a nested protocol for entanglement distribution over 9000 km, the entanglement sources need to produce entangled photons with a rate $R_{\text{eps}} = \frac{10\text{ kHz}}{\left(\varepsilon_{\text{LINK}} \cdot \varepsilon_{\text{SWAP}}^{6} \cdot \varepsilon_{\text{inout}}^{5} \cdot \varepsilon_{\text{QMEM1ms}}^{51}\right)} = 10.9$ MHz if we assume $\varepsilon_{\text{SWAP}} = 0.75$ and $\varepsilon_{\text{inout}} \cdot \varepsilon_{\text{QMEM1ms}}^{3} = 0.95$.

***Memory Storage Time $\boldsymbol{\tau_{QMEMraw}}$:*** $\boldsymbol{\tau_{QMEMraw}}$ is deduced from the roundtrip time of a single photon traveling the distance from the sender to the receiver ($d_{\text{sat}}$) and the BSWAP success message shared from the receiver to sender again plus some additional time for processing leading to $\boldsymbol{\tau_{QMEMraw} = 2d_{sat}/c + 1\ ms = 3\ ms}$.

***Storage Capacity of $\text{QMEM}_{raw}$:*** The capacity of $\text{QMEM}_{\text{raw}}$ in the sender SQCN needs to be large enough to store one photon of every generated entangled photon pair for $3\text{ ms}$ leading to a capacity of $3\text{ ms} \cdot 10.9\text{ MHz} = 32700$.

***Memory Storage Time $\boldsymbol{\tau_{QMEMsifted}}$:*** Here, we consider only the storage time on the satellites, not on the ground stations. The satellite in the last nesting layer, here $\boldsymbol{L = 5}$, needs to store its photons in the memory the longest. Due to the network structure, every satellite could be this last satellite depending on which ground stations should be connected. Therefore, we assume a necessary storage time of the $\text{QMEM}_{\text{sifted}}$ of $\boldsymbol{\tau_{QMEMsifted}} = t_{l=5} = 22$ ms.

***Storage Capacity of $\text{QMEM}_{sifted}$:*** The capacity of $\text{QMEM}_{\text{sifted}}$ needs to be large enough to store all entangled photons which reached the next satellite and lead to a successful Bell-state swap for up to $\boldsymbol{\tau_{QMEMsifted}} = t_{l=5} = 22$ ms, leading to a capacity of $22\text{ ms} \cdot 10.9\text{ MHz} \cdot \varepsilon_{\text{LINK}} \cdot \varepsilon_{\text{SWAP}} = 1630$.

## 5.3 Advantage of a satellite network with an inter-satellite distance of 300 km

In different publications, calculations have shown that a direct optical link (if geometrically possible) between two satellites leads to higher ebit rates than using intermediate repeater stations. The reason for this different statement is based on assumptions on the efficiencies of the Bell-state swap and the memories. In previous publications, total efficiencies for repeater of e.g., $\eta = 0.1$ [56] have been assumed, whereas the efficiency of the repeater actions in our proposal are of the order of $\eta \approx \varepsilon_{\text{SWAP}} \cdot \varepsilon_{\text{inout}} \cdot \varepsilon_{\text{QMEM1ms}}^{10} = 0.66$. With the help of a back-of-the-envelope calculation, we can estimate the necessary average efficiency of the repeater such that a nested repeater protocol as suggested in this paper leads to a higher end-to-end rate of entangled photons than a direct link:

The link efficiency $\varepsilon_{\text{LINK}}$ is dominated by the geometric loss and thus decreases quadratically with the distance $d_{\text{sat}}$ between two satellites. Thus, we assume $\varepsilon_{\text{LINK}}(d_{\text{sat}}) = 0.00905 \cdot \left(\frac{300\text{ km}}{d_{\text{sat}}}\right)^{2}$. For a direct distribution of entanglement, it is useful to verify the arrival of an entangled photon via BSWAP, too. Thus, the efficiency for a direct distribution of entangled photons pairs is given by $\varepsilon_{\text{direct}}(9000\text{ km}) = 0.00905 \cdot \left(\frac{300\text{ km}}{9000\text{ km}}\right)^{2} \cdot \varepsilon_{\text{SWAP}}$.

On the other hand, the overall efficiency using the above-described nested protocol with satellites every 300 km is given by $\varepsilon_{\text{VLEO}}(9000\text{ km}) = 0.00905 \cdot \varepsilon_{\text{SWAP}} \cdot \varepsilon_{\text{SWAP}}^{5} \cdot \varepsilon_{\text{memory}}^{5}$. Here, for simplicity, we neglect the time-dependent storage efficiency and assumed therefore $\varepsilon_{\text{memory}} \approx \varepsilon_{\text{inout}} \cdot \varepsilon_{\text{QMEM}}^{\text{average}}$. As a consequence, a repeater scheme with a VLEO network leads to an overall better performance if $\left(\frac{300\text{ km}}{9000\text{ km}}\right)^{2/5} \approx 0.26 < \varepsilon_{\text{SWAP}} \cdot \varepsilon_{\text{memory}}$.

## 5.4 Elementary approach of entanglement distribution

In the following, we describe the elementary protocol to generate 10 kebit/s between two end nodes A and B over a total distance of $d_{AB} = 1500$ km with the help of a network of 6 SQCNs with satellites every $d_{\text{SQCN}} = 300$ km. We give a rough estimation of the necessary parameters based on simplified assumptions:

- $t = 0$ ms: All SQCNs start to generate entangled photon pairs with rate $R_{\text{eps}}$ and store one photon of each pair in $\text{QMEM}_{\text{raw}}$, sending the other to a neighboring SQCN.
- $t = 1\text{ ms} = d_{\text{AB}}/c_{\text{light}}$: Photons arrive at the neighboring SQCN with a success probability $\varepsilon_{\text{LINK}}$. The neighboring SQCN also generates a photon pair and performs a Bell-state measurement. On average, the Bell-state measurement gives positive feedback with the rate

  $$R_{\text{gen}} = R_{\text{eps}} \cdot \varepsilon_{\text{LINK}} \cdot \varepsilon_{\text{SWAP}}.$$

  The measurement outcome is communicated back to the sending SQCN. Photons corresponding to a positive measurement outcome are (further) stored in the memory at both SQCNs.
- $t = 2$ ms: Earliest time feedback from the neighboring SQCN can arrive.

- $t = 3$ ms or earlier: The SQCN has successfully exchanged several pairs of entangled photons with its predecessor- and successor SQCN. All SQCNs start to perform Bell-state measurements. Photons are lost due to write into and readout from the memory ($\varepsilon_{\text{inout}}$), decay of the memory ($\varepsilon_{\text{QMEM1ms}}$) and limited success probability of the Bell-state measurement. All SQCNs send a success message to a network control unit or directly to the end users. The entanglement distribution succeeds if all Bell-state measurements have been successful. This happens with a rate approximately given by

$$R_{\text{dis}} = R_{\text{gen}} \cdot \left(\varepsilon_{\text{SWAP}} \cdot \varepsilon_{\text{inout}} \cdot \varepsilon_{\text{QMEM1ms}}^{3}\right)^{6}.$$

***Entangled photon pairs generation rate $R_{eps}$:*** Following the elementary approach for entanglement distribution over 1500 km, the entanglement source need to produce entangled photons with a rate $R_{\text{eps}} = \frac{10 \text{ kHz}}{\left(\varepsilon_{\text{LINK}} \cdot \varepsilon_{\text{SWAP}}^{7} \cdot \varepsilon_{\text{inout}}^{6} \cdot \varepsilon_{\text{QMEM1ms}}^{18}\right)} = 11.7$ MHz if we assume $\varepsilon_{\text{SWAP}} = 0.75$ and $\varepsilon_{\text{inout}} \cdot \varepsilon_{\text{QMEM1ms}}^{3} = 0.95$.

***Memory Storage Time for $\boldsymbol{\tau_{QMEMraw}}$:*** $\boldsymbol{\tau_{QMEMraw}}$ is deduced from the roundtrip time of a single photon traveling the distance from the sender to the receiver ($d_{\text{sat}}$) and the BSWAP success message shared from the receiver to sender again plus some additional time for processing leading to $\boldsymbol{\tau_{QMEMraw} = 2d_{sat}/c + 1\ ms = 3\ ms}$.

***Storage Capacity of $QMEM_{raw}$:*** The capacity of $\text{QMEM}_{\text{raw}}$ in the sender SQCN needs to be large enough to store one photon of every generated entangled photon pair for $3 \text{ ms}$ leading to a capacity of $3 \text{ ms} \cdot 11.7 \text{ MHz} = 35100$.

In summary, the elementary protocol with 5+1 satellites involved needs a similar entangled photon pair generation rate, storage time, and capacity for $\text{QMEM}_{\text{raw}}$ as a nested protocol with $L = 5$ layers. However, it does not need an additional $\text{QMEM}_{\text{sifted}}$ with longer memory time.

# 6 Data availability

Data will be made available upon reasonable request

# 7 Code availability

Code will be made available upon reasonable request

# 8 Acknowledgement

# 9 Author contributions:

JB, SW, and KB conceived the idea and performed the analysis and interpretation of the calculations.
JB, SW, MZ, LP, AS, BK, BD, CL, AB, DBK, PK, and KB contributed to the design aspects of the network, possible applications and drafted and revised the manuscript. SW and JB contributed equally to this work.

# 10 Competing interests:

Kai Bongs, Sabine Wölk, Matthias Zimmermann, Lukas Pausch, Benjamin Desef, Alexander Sauer and Jakob Buchheim are inventors on a pending patent application, 2026110420462391DE filed by Deutsches Zentrum für Luft- und Raumfahrt e. V. DLR on 04.11.2026, covering the described the mechanisms for satellite-based Quantum Communication. The application is currently pending. The remaining authors declare no competing interests.